\documentclass[aps,pra,reprint,showpacs,notitlepage,superscriptaddress,twocolumn]{revtex4-2}
\usepackage{amssymb}
\usepackage{mathrsfs}
\usepackage{amsfonts}
\usepackage{graphicx}
\usepackage{amsmath}
\usepackage{dcolumn}
\usepackage{color}
\usepackage{subfigure}
\usepackage{epsfig}
\usepackage{soul}
\usepackage[colorlinks,linkcolor=blue,citecolor=blue,hyperindex,bookmarks=false,pdfstartview=FitH]{hyperref}

\providecommand{\U}[1]{\protect\rule{.1in}{.1in}}

\newcommand{\figpanel}[2]{\hyperref[#1]{\ref*{#1}(#2)}}
\renewcommand{\eqref}[1]{\hyperref[#1]{(\ref*{#1})}}

\begin{document}

\title{Spin squeezing and multipartite entanglement with giant atoms}

\author{Peng-Fei Wang}
\affiliation{School of Physics, Hainan Normal University, Haikou 571158, People’s Republic of China}
\author{Lei Huang}
\affiliation{School of Physics, Hainan Normal University, Haikou 571158, People’s Republic of China}
\author{De-Bo Wang}
\affiliation{School of Physics, Hainan Normal University, Haikou 571158, People’s Republic of China}
\author{Han-Xiao Zhang}
\affiliation{School of Physics, Hainan Normal University, Haikou 571158, People’s Republic of China}
\author{Hong Yang}
\affiliation{School of Physics, Hainan Normal University, Haikou 571158, People’s Republic of China}
\author{Dong Yan}
\email{yand@hainnu.edu.cn}
\affiliation{School of Physics, Hainan Normal University, Haikou 571158, People’s Republic of China}

\date{\today}

\begin{abstract}
We investigate autonomous generation and protection of spin squeezing and multipartite entanglement in giant-atom arrays coupled to a common vacuum waveguide. Multipath interference creates a dark subspace that preserves populations and coherences without continuous driving or nonclassical input. For two giant atoms, two dark-state branches emerge. In Case~I, phase variations modify the relaxation rate and common precession frequency but leave the persistent squeezing and concurrence unchanged away from full decoupling; in Case~II, the phase-dependent dark-state composition enhances persistent squeezing. For $N$ atoms, sublattice permutation symmetry and excitation-sector transfer reduce the $2^{N}$ Hilbert space to a dark subspace of dimension $\lfloor N/2\rfloor+1$, enabling calculations up to $N=600$. As $N$ grows, squeezing strengthens and the maximum QFI density increases, while the QFI-certified entanglement-depth bound grows stepwise and exhibits even--odd finite-size effects from sublattice imbalance. These results provide a scalable route to autonomous many-body quantum resources in waveguide QED.
%摘要修改2026/12/14
\end{abstract}

\maketitle
\section{Introduction}
\label{section1}

Spin squeezing~\cite{PhysRevA.46.R6797,PhysRevA.47.5138,PhysRevA.50.67} is an important nonclassical resource for quantum information processing, quantum simulation, and quantum metrology~\cite{ma2011quantum}. By suppressing fluctuations in a collective-spin component, it enables measurement precision beyond the standard quantum limit and provides a useful indicator of many-body entanglement~\cite{kang2019entanglement,RevModPhys.80.517,guhne2009entanglement}. Spin squeezing can also enhance quantum communication~\cite{you2005superconducting,you2011atomic,shevchenko2010landau}, quantum memories, and quantum-gate operations~\cite{kang2019entanglement}. It has been widely investigated in atomic clocks~\cite{PhysRevA.50.67,appel2009mesoscopic,PhysRevLett.83.2274,bigelow2001squeezing,PhysRevLett.92.230801,PhysRevA.71.043807,polzik2008squeeze,meiser2008spin,PhysRevLett.104.250801}, quantum magnetometers~\cite{PhysRevLett.109.253605,PhysRevLett.104.093602,PhysRevA.86.023803}, and atomic interferometers~\cite{gross2010nonlinear,PhysRevA.50.67,malia2022distributed}. These advances motivate the search for platforms capable of both generating and preserving spin squeezing.

Giant atoms provide such a platform in waveguide quantum electrodynamics (QED)~\cite{fiveyear}. Unlike pointlike atoms with local coupling, a giant atom couples to a waveguide at multiple spatially separated points, so that the phase shifts between different coupling paths produce tunable multipath interference. This interference gives rise to frequency-selective relaxation~\cite{fiveyear,gustafsson2014propagating,LambAFK}, decoherence-free interactions~\cite{braidedkannan2020waveguide,NoriGA,FCdeco,complexDFI,PhysRevA.105.023712,PhysRevA.107.013710,PhysRevResearch.6.043222,leonforte2024quantum}, chiral spontaneous emission~\cite{PhysRevX.13.021039,chen2023giant,du2022giant,wang2022chiral,wang2024unconventional,crzs-k718}, anomalous single-photon scattering~\cite{ZhaoWGA,DLlambda1,DLlambda2,JiaGA1,YinGA,ZhuYTGA,CYTcp,ZhouJGA,PhysRevA.109.063703,nnmt-8492}, non-Markovian dynamics~\cite{andersson2019non,guo2017giant,du2022giantPRR,xu2024catch,PhysRevA.109.023712}, and unconventional bound states~\cite{WXchiral1,oscillating1,PhysRevA.107.023716,PhysRevA.111.053710}. Giant atoms have been realized in superconducting quantum circuits coupled to surface-acoustic-wave waveguides~\cite{gustafsson2014propagating,andersson2019non} and microwave transmission lines~\cite{braidedkannan2020waveguide,PhysRevX.13.021039,vadiraj2021engineering}. Proposed implementations also include optical lattices~\cite{gonzalez2019engineering}, coupled waveguide arrays~\cite{longhi2020photonic,PhysRevA.107.023716}, Rydberg-atom systems~\cite{chen2023giant,chen2024giant,cc46-f919}, synthetic photonic dimensions~\cite{du2022giant,xiao2022bound}, and spin ensembles~\cite{wang2022giant}. The resulting control over coherent exchange and collective dissipation makes giant-atom systems well suited for generating and preserving spin squeezing.

\begin{figure*}[t]
    \centering
    \includegraphics[width=1\linewidth]{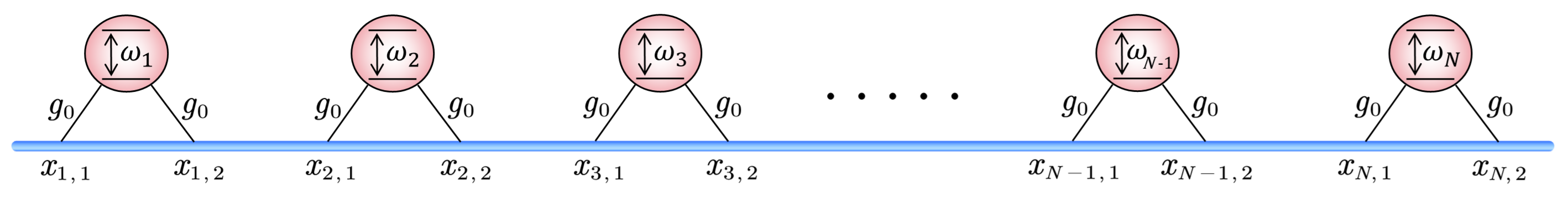}
    \caption{Schematic of $N$ two-level giant atoms coupled to a common waveguide through two spatially separated coupling points per atom, with a uniform atom--waveguide coupling strength $g_0$ at each coupling point. The $j$th atom has transition frequency $\omega_j$, and the position of its $n$th coupling point is denoted by $x_{j,n}$.}
    \label{FIG1}
\end{figure*}

Existing approaches to persistent spin squeezing broadly follow two routes. One combines nonlinear one-axis-twisting dynamics with a tailored environment~\cite{PhysRevA.101.022327}, whereas the other relies on dissipative state preparation through collective emission and coherent control~\cite{PhysRevLett.110.120402,PhysRevLett.132.033601} or coupling to engineered squeezed reservoirs~\cite{PhysRevX.12.011015,qbfk-zrzc}. In contrast, coupling giant atoms to a common vacuum waveguide enables autonomous persistent spin squeezing under fixed parameters once the initial coherent spin state (CSS) is prepared, without continuous driving, measurement feedback, parameter switching, or nonclassical input fields. Phase-controlled multipath interference creates a collective dark subspace whose protected populations and coherences sustain persistent spin squeezing and entanglement after the radiative components decay. For two giant atoms, requiring a zero-decay collective mode that is also invariant under the effective Hamiltonian yields two dark-state branches. In Case I, varying the phase shifts along the dark-state branch changes the relaxation rate and the common precession frequency, while leaving the persistent spin squeezing and concurrence unchanged except at the fully decoupled point. In Case II, the phase shift controls the dark-state composition and dissipative branching, making both persistent quantities tunable and causing their optima to occur at different phases.

For an array of $N$ giant atoms, sublattice permutation symmetry reduces the Hilbert-space dimension exactly from $2^N$ to $(\lceil N/2\rceil+1)(\lfloor N/2\rfloor+1)$. Resolving the dissipative transfer among excitation sectors then allows the stationary density matrix to be constructed directly in a dark subspace of dimension $\lfloor N/2\rfloor+1$, avoiding long-time integration of the full master equation and enabling calculations up to $N=600$. As $N$ increases, the minimum persistent spin-squeezing parameter decreases overall, whereas the maximum persistent quantum Fisher information (QFI) density and its certified lower bound on the entanglement depth increase. The sublattice imbalance for odd $N$ produces finite-size even--odd oscillations, and the entanglement-depth bound changes stepwise when these QFI oscillations cross successive $\ell$-producibility thresholds.

This paper is organized as follows. Section~\ref{section2} introduces the system model and dynamical equations. Section~\ref{section3} derives the two-atom dark-state conditions and analyzes persistent spin squeezing and entanglement in the two phase branches. Section~\ref{section4} develops the symmetry-reduced treatment of the $N$-atom array and examines the atom-number dependence of persistent spin squeezing, QFI, and the QFI-certified entanglement depth. Section~\ref{section5} presents the conclusions.

\section{Model and dynamical equations}
\label{section2}

We consider $N$ two-level giant atoms coupled to a one-dimensional (1D) vacuum waveguide,
with each atom coupled at two spatially separated points. The $n$th
coupling point of atom $j$ is at $x_{j,n}$, where $j=1,\ldots,N$ and
$n=1,2$; Fig.~\ref{FIG1} shows the separate configuration. Setting
$\hbar=1$, the Hamiltonian reads
\begin{equation}
\begin{split}
H={}&\sum_{j=1}^{N}\omega_j\sigma_j^+\sigma_j^-
+\sum_k\omega_k c_k^\dagger c_k\\
&+\sum_{j=1}^{N}\sum_{n=1}^{2}\sum_k
\left(g_0 e^{ikx_{j,n}}c_k\sigma_j^++\mathrm{H.c.}\right).
\end{split}
\label{EQ1}
\end{equation}
Here, $\omega_j$ is the transition frequency of atom $j$, and
$\sigma_j^+=|e_j\rangle\langle g_j|$ and
$\sigma_j^-=|g_j\rangle\langle e_j|$ are the raising and lowering operators between the ground state $|g_j\rangle$ and the excited
state $|e_j\rangle$. The operators $c_k^\dagger$ and $c_k$ create and
annihilate a waveguide photon with wave vector $k$ and frequency
$\omega_k$. The atom--waveguide coupling amplitude $g_0$ is uniform across all coupling points, with the propagation phase at each point encoded in $e^{ikx_{j,n}}$.

In the interaction picture, the Hamiltonian becomes
\begin{equation}
H_{\mathrm{I}}(t)
= g_0\sum_{j=1}^{N}\sum_{n=1}^{2}\sum_k
\left[
e^{ikx_{j,n}}e^{-i(\omega_k-\omega_j)t}c_k\sigma_j^+
+\mathrm{H.c.}
\right].
\label{EQ2}
\end{equation}
Treating the waveguide as the sole reservoir for the atoms, the Markovian
master equation is~\cite{breuer2002theory}
\begin{equation}
\dot{\rho}(t)
= -\int_0^\infty \mathrm{d}\tau\,
\mathrm{Tr}_w\!\left[
H_{\mathrm{I}}(t),
\left[H_{\mathrm{I}}(t-\tau),\rho_w\otimes\rho(t)\right]
\right],
\label{EQ3}
\end{equation}
where $\rho(t)$ is the reduced density matrix of the $N$ giant atoms
and $\mathrm{Tr}_w$ traces over the waveguide field. The waveguide field is
initially in vacuum, $\rho_w=|0\rangle_w\langle 0|$, and remains
unchanged under the Born--Markov approximation. We take identical
atomic frequencies, $\omega_j\equiv\omega_0$, and linearize the
dispersion as $\omega_k\approx\omega_0+(k-k_0)v_g$ within the
Wigner--Weisskopf approximation, with $k_0$ and $v_g$ the wave vector
and group velocity at $\omega_0$~\cite{PhysRevLett.95.213001,PhysRevA.79.023837,agarwal2012quantum}.

Eliminating the waveguide degrees of freedom gives the master
equation for the giant atoms,
\begin{equation}
\begin{split}
\dot{\rho}(t)={}&-i\left[H_{\mathrm{eff}}^{(N)},\rho(t)\right]\\
&+\sum_{j=1}^{N}\Gamma_j
\left[
\sigma_j^-\rho(t)\sigma_j^+
-\frac{1}{2}\left\{\sigma_j^+\sigma_j^-,\rho(t)\right\}
\right]\\
&+\sum_{\substack{i,j=1\\ i\neq j}}^{N}\Gamma_{ji}
\left[
\sigma_j^-\rho(t)\sigma_i^+
-\frac{1}{2}\left\{\sigma_i^+\sigma_j^-,\rho(t)\right\}
\right],
\end{split}
\label{EQ4}
\end{equation}
with $\{A,B\}=AB+BA$. The coherent effective Hamiltonian is
\begin{equation}
H_{\mathrm{eff}}^{(N)}
= \sum_{j=1}^{N}\Delta_j\sigma_j^+\sigma_j^-
+\sum_{1\leqslant i<j\leqslant N}g_{ji}
\left(
\sigma_j^+\sigma_i^-+\sigma_i^+\sigma_j^-
\right),
\label{EQ5}
\end{equation}
where
$\Delta_j=\frac{\Gamma}{2}\sum_{n,m=1}^{2}\sin\Phi_{jn,jm}$ is the
waveguide-induced frequency shift of atom $j$, and
$g_{ji}=\frac{\Gamma}{2}\sum_{n,m=1}^{2}\sin\Phi_{jn,im}$ is the
coherent exchange coupling between atoms $j$ and $i$. The effective
decay rate of atom $j$ is
$\Gamma_j=\Gamma\sum_{n,m=1}^{2}\cos\Phi_{jn,jm}$, and the collective
decay rate between atoms $j$ and $i$ is
$\Gamma_{ji}=\Gamma\sum_{n,m=1}^{2}\cos\Phi_{jn,im}$. Here,
$\Phi_{jn,im}=k_0|x_{j,n}-x_{i,m}|$ is the propagation phase
accumulated between the corresponding coupling points, and
$\Gamma=4\pi g_0^2/v_g$ is the single-point reference decay rate.

%In the $N$-atom product basis, $\rho(t)$ is a $2^{N}\times 2^{N}$ matrix. 

Spin squeezing can be characterized by several criteria, among which we adopt the Kitagawa--Ueda parameter~\cite{PhysRevA.47.5138}
\begin{equation}
\xi_{N}(t) = \frac{4[\Delta J_{\perp,\min}(t)]^{2}}{N}.
\label{EQ6}
\end{equation}
Here, $\Delta J_{\perp,\min}(t)$ is the minimum standard deviation of
the collective-spin component at time $t$, minimized over all
directions perpendicular to the instantaneous mean spin direction. Throughout this work, the initial
atomic state is a CSS~\cite{radcliffe1971some},
\begin{equation}
|\psi_{\mathrm{CSS}}(\theta,\phi)\rangle
= \bigotimes_{j=1}^{N}|\psi_{j}\rangle,
\label{EQ12}
\end{equation}
with
$|\psi_{j}\rangle=\cos\frac{\theta}{2}|e\rangle_{j}
+e^{i\phi}\sin\frac{\theta}{2}|g\rangle_{j}$ the single-particle state of atom $j$. Here, $\theta$ and $\phi$
are the polar and azimuthal angles on the Bloch sphere, so the
$N$-atom CSS is a fully symmetric product state with all spins aligned
along the same direction $(\theta,\phi)$. It serves both as the
initial state and as the reference for spin squeezing: a CSS has $\xi_{N}=1$, and $\xi_{N}<1$ indicates squeezing below the CSS limit.

\section{Analytically solvable squeezing and entanglement in two-atom systems}
\label{section3}

\subsection{Dark-state conditions for two giant atoms}

In our scheme, the waveguide is initially in vacuum, and no driving is applied
after state preparation.
%Since $H_{\mathrm{eff}}^{(N)}$ conserves the
%total excitation number, the system would relax to the unentangled,
%unsqueezed ground state if all collective modes decayed.
Persistent
spin squeezing and entanglement therefore require a nontrivial dark
state that contains an excited-state component, corresponds to a
zero-decay collective mode, and is invariant under
$H_{\mathrm{eff}}^{(N)}$.

We first consider two giant atoms in the separate configuration, with coupling
points ordered as $x_{1,1}\leqslant x_{1,2}\leqslant x_{2,1}\leqslant
x_{2,2}$. The accumulated phase shifts across the three adjacent
intervals are $\Phi_1=k_0(x_{1,2}-x_{1,1})$,
$\Phi_2=k_0(x_{2,1}-x_{1,2})$, and
$\Phi_3=k_0(x_{2,2}-x_{2,1})$. From Eq.~\eqref{EQ4}, the collective
decay matrix of the two atoms is
\begin{equation}
\Gamma_{2} = 4\Gamma
\begin{pmatrix}
\cos^{2}\frac{\Phi_{1}}{2} &
\cos\frac{\Phi_{1}}{2}\cos\frac{\Phi_{3}}{2}\cos\Psi\\[4pt]
\cos\frac{\Phi_{1}}{2}\cos\frac{\Phi_{3}}{2}\cos\Psi &
\cos^{2}\frac{\Phi_{3}}{2}
\end{pmatrix},
\label{EQ7}
\end{equation}
where $\Psi=\Phi_{2}+(\Phi_{1}+\Phi_{3})/2$. Its two eigenvalues are
the decay rates of the two collective dissipative modes. A nontrivial
dark state requires a zero eigenvalue, i.e.,
$\det\Gamma_{2}=0$, which gives
\begin{equation}
16\Gamma^{2}\cos^{2}\frac{\Phi_{1}}{2}\cos^{2}\frac{\Phi_{3}}{2}
\sin^{2}\Psi = 0.
\label{EQ8}
\end{equation}
Excluding the fully decoupled cases in which either atom is decoupled
from the waveguide by destructive interference, a nontrivial
zero-decay mode requires $\Psi=m\pi$ with $m\in\mathbb{Z}$.

A zero eigenvalue alone does not guarantee a persistent dark state:
$H_{\mathrm{eff}}^{(N)}$ must also leave the corresponding mode
invariant rather than coupling it to the radiative subspace. For
$\Psi=m\pi$, the coherent exchange vanishes and Eq.~\eqref{EQ5}
reduces to
\begin{equation}
H_{\mathrm{eff}}^{(2)}
= \Gamma\sin\Phi_{1}\sigma_{1}^{+}\sigma_{1}^{-}
+\Gamma\sin\Phi_{3}\sigma_{2}^{+}\sigma_{2}^{-}.
\label{EQ9}
\end{equation}
The zero eigenmode of $\Gamma_{2}$ generally contains both
$|e_{1}g_{2}\rangle$ and $|g_{1}e_{2}\rangle$. It is an eigenstate of
$H_{\mathrm{eff}}^{(2)}$ only if the two components acquire the same
frequency shift, i.e., $\sin\Phi_{1}=\sin\Phi_{3}$.

Within $0\leqslant\Phi_{1,3}\leqslant\pi$, combining this condition
with $\Psi=m\pi$ yields two dark-state branches,
\begin{equation}
\begin{aligned}
\text{Case I:}\quad & \Phi_{3}=\Phi_{1},\quad
\Phi_{2}=m\pi-\Phi_{1},\\
\text{Case II:}\quad & \Phi_{3}=\pi-\Phi_{1},\quad
\Phi_{2}=\left(m-\tfrac{1}{2}\right)\pi.
\end{aligned}
\label{EQ10}
\end{equation}
Besides the zero-excitation dark state
$|D_{0}\rangle=|g_{1}g_{2}\rangle$, the single-excitation dark states
of the two branches are
\begin{equation}
\begin{aligned}
|D_{1}^{\mathrm{I}}\rangle
&=\frac{|e_{1}g_{2}\rangle-\cos\Psi|g_{1}e_{2}\rangle}{\sqrt{2}},\\
|D_{1}^{\mathrm{II}}\rangle
&=\sin\frac{\Phi_{1}}{2}|e_{1}g_{2}\rangle
-\cos\Psi\cos\frac{\Phi_{1}}{2}|g_{1}e_{2}\rangle.
\end{aligned}
\label{EQ11}
\end{equation}
With $\Psi=m\pi$, $\cos\Psi=(-1)^{m}$ fixes the relative sign, and
both states are normalized. The two excitation components have equal
weight in Case I but vary with $\Phi_{1}$ in Case II. Both branches
support a zero-decay collective mode invariant under
$H_{\mathrm{eff}}^{(N)}$, providing the dark-state structure required
for persistent spin squeezing.
% 看到这里
\subsection{Persistent spin squeezing and entanglement in Case I}

\begin{figure}[htbp]
    \centering
    \includegraphics[width=\linewidth]{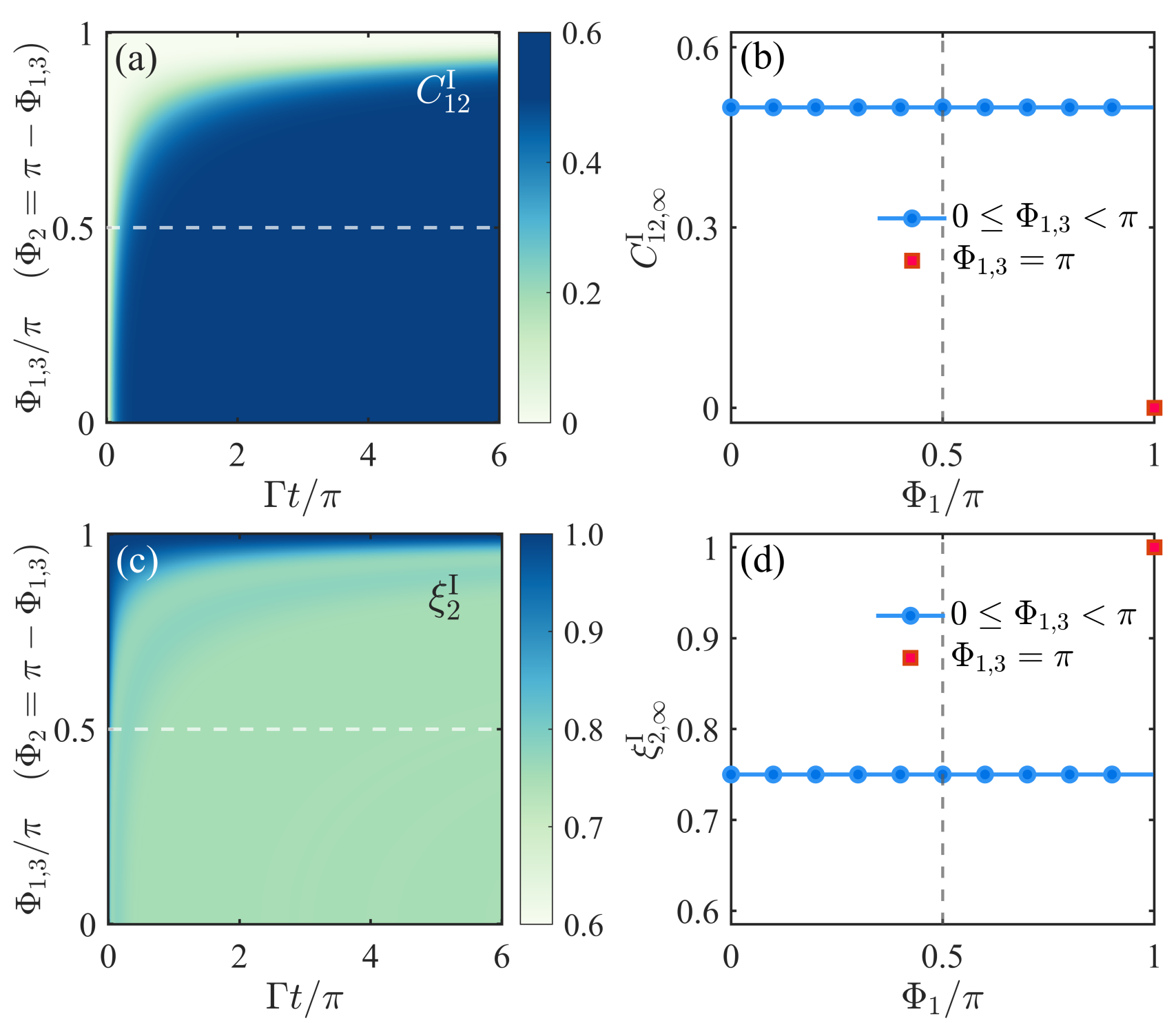}
    \caption{(a) Concurrence $C_{12}^{\mathrm I}$ as a function of the intra-atomic phase shift $\Phi_{1,3}$ and evolution time $\Gamma t$. (b) Corresponding persistent concurrence $C_{12,\infty}^{\mathrm I}$ as a function of $\Phi_{1,3}$. (c) Spin-squeezing parameter $\xi_2^{\mathrm I}$ as a function of $\Phi_{1,3}$ and $\Gamma t$. (d) Corresponding persistent spin-squeezing parameter $\xi_{2,\infty}^{\mathrm I}$ as a function of $\Phi_{1,3}$. The dashed lines mark $\Phi_{1,2,3}=\pi/2$.  Other parameters satisfy  $\Phi_2=\pi-\Phi_1$, $\Phi_3=\Phi_1$, and $(\theta,\phi)=(\pi/2,0)$.}
    \label{FIG2}
\end{figure}

%%%%%%%%%%%%%%%%%%%%%%%%%%%%%%%%%%%%%%

We first consider Case I with $m=1$, so $\Phi_{3}=\Phi_{1}$ and
$\Phi_{2}=\pi-\Phi_{1}$. Since $\Phi_{1}=\Phi_{3}$, the common
intra-atomic phase shift is denoted by $\Phi_{1,3}$. The two atoms
then acquire the same frequency shift, the collective decay matrix has
only one nonzero eigenvalue, and Eq.~\eqref{EQ4} reduces to
\begin{equation}
\begin{aligned}
\dot{\rho}_{2}^{\mathrm{I}}(t)
={}&-i\left[\Gamma\sin\Phi_{1,3}
\left(\sigma_{1}^{+}\sigma_{1}^{-}+\sigma_{2}^{+}\sigma_{2}^{-}\right),
\rho_{2}^{\mathrm{I}}(t)\right]\\
&+2\Gamma\left(1+\cos\Phi_{1,3}\right)
\mathcal{D}[S_{2,-}^{\mathrm{I}}]\rho_{2}^{\mathrm{I}}(t),
\end{aligned}
\label{EQ13}
\end{equation}
where $S_{2,-}^{\mathrm{I}}=\sigma_{1}^{-}-\sigma_{2}^{-}$ and
$\mathcal{D}[S]\rho=S\rho S^{\dagger}
-\{S^{\dagger}S,\rho\}/2$.

For two atoms, entanglement is quantified by the
concurrence~\cite{PhysRevLett.130.053601,PhysRevLett.80.2245,PhysRevA.63.052302}
\begin{equation}
C_{12}(t)
= \max\left\{0,\sqrt{\lambda_{1}}-\sqrt{\lambda_{2}}
-\sqrt{\lambda_{3}}-\sqrt{\lambda_{4}}\right\},
\label{EQ14}
\end{equation}
where $\lambda_{i}$ are the eigenvalues, in decreasing order, of
$\sqrt{\rho(t)}(\sigma_{y}\otimes\sigma_{y})\rho^{*}(t)
(\sigma_{y}\otimes\sigma_{y})\sqrt{\rho(t)}$, with $\sigma_{y}$ the
Pauli matrix. For the initial state $|\Psi_{\mathrm{CSS}}(\pi/2,0)\rangle$, Eq.~\eqref{EQ13} gives
\begin{equation}
C_{12}^{\mathrm{I}}(\Phi_{1,3},t)
= \frac{1}{2}\left[1-e^{-\tau}-\tau e^{-2\tau}\right],
\label{EQ15}
\end{equation}
where $\tau=2\Gamma(1+\cos\Phi_{1,3})t$ is the dimensionless
dissipative time. Substituting the solution of Eq.~\eqref{EQ13} into
Eq.~\eqref{EQ6} gives
\begin{equation}
\begin{aligned}
\xi_{2}^{\mathrm{I}}(\Phi_{1,3},t)
={}&\frac{1}{2[u^{2}+v^{2}]}
\Big\{v^{2}\left[3+e^{-\tau}-\tau e^{-2\tau}\right]\\
&+2u^{2}\left[1-\tau e^{-2\tau}\right]
-2uv\left[e^{-\tau}-1\right]\Big\},
\end{aligned}
\label{EQ16}
\end{equation}
with $u=1+e^{-\tau}$ and $v=-1+(1+\tau)e^{-2\tau}$. Eliminating
$\tau$ yields
\begin{equation}
\xi_{2}^{\mathrm{I}}
= \left(C_{12}^{\mathrm{I}}+z\right)
\frac{\left(2C_{12}^{\mathrm{I}}+z-z^{2}\right)^{2}
+4\left(C_{12}^{\mathrm{I}}+z\right)}
{\left(2C_{12}^{\mathrm{I}}+z-z^{2}\right)^{2}+(1+z)^{2}},
\label{EQ17}
\end{equation}
where $z$ solves $1-z+z^{2}\ln z=2C_{12}^{\mathrm{I}}$ in
$0<z\leqslant 1$.
% 改到这里
Figures~\ref{FIG2}(a) and \ref{FIG2}(c) show
$C_{12}^{\mathrm{I}}$ and $\xi_{2}^{\mathrm{I}}$ versus $\Phi_{1,3}$
and $\Gamma t/\pi$. For $0\leqslant\Phi_{1,3}<\pi$, the concurrence
increases from zero while the squeezing parameter decreases from
unity, and both approach persistent values. This follows from the
dark-state structure. For $m=1$, the zero- and single-excitation dark
states are $|D_{0}\rangle=|g_{1}g_{2}\rangle$ and
$|D_{1}^{\mathrm{I}}\rangle
=(|e_{1}g_{2}\rangle+|g_{1}e_{2}\rangle)/\sqrt{2}$, while the
radiative states are
$|B^{\mathrm{I}}\rangle
=(|e_{1}g_{2}\rangle-|g_{1}e_{2}\rangle)/\sqrt{2}$ and
$|E\rangle=|e_{1}e_{2}\rangle$. The collective jump operator satisfies
$S_{2,-}^{\mathrm{I}}|E\rangle=-\sqrt{2}|B^{\mathrm{I}}\rangle$,
$S_{2,-}^{\mathrm{I}}|B^{\mathrm{I}}\rangle
=\sqrt{2}|D_{0}\rangle$, and
$S_{2,-}^{\mathrm{I}}|D_{1}^{\mathrm{I}}\rangle
=S_{2,-}^{\mathrm{I}}|D_{0}\rangle=0$. The radiative components
therefore decay through the cascade $|E\rangle\rightarrow|B^{\mathrm{I}}\rangle\rightarrow|D_{0}\rangle$,
while $|D_{0}\rangle$ and $|D_{1}^{\mathrm{I}}\rangle$ span the dark
subspace.

For $(\theta,\phi)=(\pi/2,0)$, the stationary dark-state density
matrix in the frame corotating with the common frequency shift is
\begin{equation}
\begin{aligned}
\rho_{2,\mathrm{dark}}^{\mathrm{I},\infty}
={}&\frac{1}{2}|D_{0}\rangle\langle D_{0}|
+\frac{1}{2}|D_{1}^{\mathrm{I}}\rangle\langle D_{1}^{\mathrm{I}}|\\
&+\frac{1}{2\sqrt{2}}
\left(|D_{0}\rangle\langle D_{1}^{\mathrm{I}}|
+|D_{1}^{\mathrm{I}}\rangle\langle D_{0}|\right).
\end{aligned}
\label{EQ18}
\end{equation}
The finite population of the maximally entangled Bell state
$|D_{1}^{\mathrm{I}}\rangle$ yields persistent concurrence
$C_{12,\infty}^{\mathrm{I}}=1/2$, while the protected dark-state
population and coherence yield persistent spin squeezing
$\xi_{2,\infty}^{\mathrm{I}}=3/4$. After removing the common frequency
shift by transforming to the corotating frame, $\Phi_{1,3}$ enters the
dissipative dynamics only through $2\Gamma(1+\cos\Phi_{1,3})$.
Increasing $\Phi_{1,3}$ therefore slows relaxation toward the
stationary dark state without changing either persistent value, as
shown in Figs.~\ref{FIG2}(b) and \ref{FIG2}(d). In the laboratory
frame, $\Phi_{1,3}$ also changes the common precession frequency, but
this global rotation affects neither the concurrence nor the
squeezing parameter. At $\Phi_{1,3}=\pi$, the Case-I condition gives
$\Phi_{2}=0$, and destructive interference fully decouples the atoms
from the waveguide. The absence of dissipative transfer leaves the
system in its initial CSS, giving
$C_{12}^{\mathrm{I}}(t)=0$ and $\xi_{2}^{\mathrm{I}}(t)=1$, as
indicated by the red squares in Figs.~\ref{FIG2}(b) and
\ref{FIG2}(d).

\subsection{Persistent spin squeezing and entanglement in Case II}
We next consider Case II with $m=1$, for which $\Phi_2=\pi/2$ and $\Phi_3=\pi-\Phi_1$. The corresponding single-excitation dark and bright states are $|D_1^{\mathrm{II}}\rangle=\sin(\Phi_1/2)|e_1g_2\rangle+\cos(\Phi_1/2)|g_1e_2\rangle$ and $|B^{\mathrm{II}}\rangle=\cos(\Phi_1/2)|e_1g_2\rangle-\sin(\Phi_1/2)|g_1e_2\rangle$, respectively. Under these phase conditions, the master equation in Eq.~\eqref{EQ4} reduces to
\begin{equation}
\begin{aligned}
\dot{\rho}_{2}^{\mathrm{II}}(t)
={}&-i\left[
\Gamma\sin\Phi_1
\left(
\sigma_1^+\sigma_1^-
+
\sigma_2^+\sigma_2^-
\right),
\rho_{2}^{\mathrm{II}}(t)
\right]
\\
&+4\Gamma\mathcal{D}[S_{2,-}^{\mathrm{II}}]
\rho_{2}^{\mathrm{II}}(t),
\end{aligned}
\label{EQ19}
\end{equation}
where $S_{2,-}^{\mathrm{II}}=\cos(\Phi_1/2)\sigma_1^--\sin(\Phi_1/2)\sigma_2^-$. The collective jump operator satisfies $S_{2,-}^{\mathrm{II}}|D_1^{\mathrm{II}}\rangle=0$, $S_{2,-}^{\mathrm{II}}|B^{\mathrm{II}}\rangle=|D_0\rangle$, and $S_{2,-}^{\mathrm{II}}|E\rangle=\cos\Phi_1|D_1^{\mathrm{II}}\rangle-\sin\Phi_1|B^{\mathrm{II}}\rangle$. Although the nonzero collective decay rate remains $4\Gamma$, both the dark-state composition and the decay branching from $|E\rangle$ vary with $\Phi_1$. The phase shift therefore controls the populations and coherence retained in the dark subspace.

In this subsection, the initial CSS is fixed at $(\theta,\phi)=(\pi/2,0)$, so that the mean spin points along the positive $J_x$ axis and each atom is prepared in
$(|e_j\rangle+|g_j\rangle)/\sqrt{2}$. Defining $\eta=\sin\Phi_1$, the stationary dark-state density matrix in the corotating frame is
\begin{equation}
\begin{aligned}
\rho_{2,\mathrm{dark}}^{\mathrm{II},\infty}
={}&
P_0|D_0\rangle\langle D_0|
+
P_1|D_1^{\mathrm{II}}\rangle
\langle D_1^{\mathrm{II}}|
\\
&+
P_{10}
\left(
|D_0\rangle\langle D_1^{\mathrm{II}}|
+
|D_1^{\mathrm{II}}\rangle\langle D_0|
\right).
\end{aligned}
\label{EQ20}
\end{equation}
Here, $P_0=(2-\eta+\eta^2)/4$ and $P_1=(2+\eta-\eta^2)/4$ are the persistent populations of $|D_0\rangle$ and $|D_1^{\mathrm{II}}\rangle$, respectively, and $P_{10}=\sqrt{1+\eta}(2-\eta)/4$ is their protected coherence amplitude.

The corresponding persistent concurrence and spin-squeezing parameter are
\begin{equation}
\begin{aligned}
&C_{12,\infty}^{\mathrm{II}}(\Phi_1)
=
\frac{\eta(2+\eta-\eta^2)}{4},
\\
&\xi_{2,\infty}^{\mathrm{II}}(\Phi_1)
=
\frac{
(4+2\eta+\eta^2-\eta^3)
(2-\eta+\eta^2)^2
}{
8\left[4+\eta^2(1-\eta)^2\right]
}.
\end{aligned}
\label{EQ21}
\end{equation}
For $0<\eta\leqslant1$, these quantities also satisfy
\begin{equation}
\xi_{2,\infty}^{\mathrm{II}}
=
\frac{
\left(1+C_{12,\infty}^{\mathrm{II}}\right)
\left(\eta-C_{12,\infty}^{\mathrm{II}}\right)^2
}{
\left(C_{12,\infty}^{\mathrm{II}}\right)^2+\left(\eta-C_{12,\infty}^{\mathrm{II}}\right)^2
}.
\label{EQ22}
\end{equation}
The endpoint $\eta=0$ follows by continuity and gives $C_{12,\infty}^{\mathrm{II}}=0$ and $\xi_{2,\infty}^{\mathrm{II}}=1/2$. Along each symmetric phase branch, both quantities are determined by $\eta$, but their dependence on $\eta$ is not monotonic in the same manner.

\begin{figure}[htbp]
    \centering
    \includegraphics[width=\linewidth]{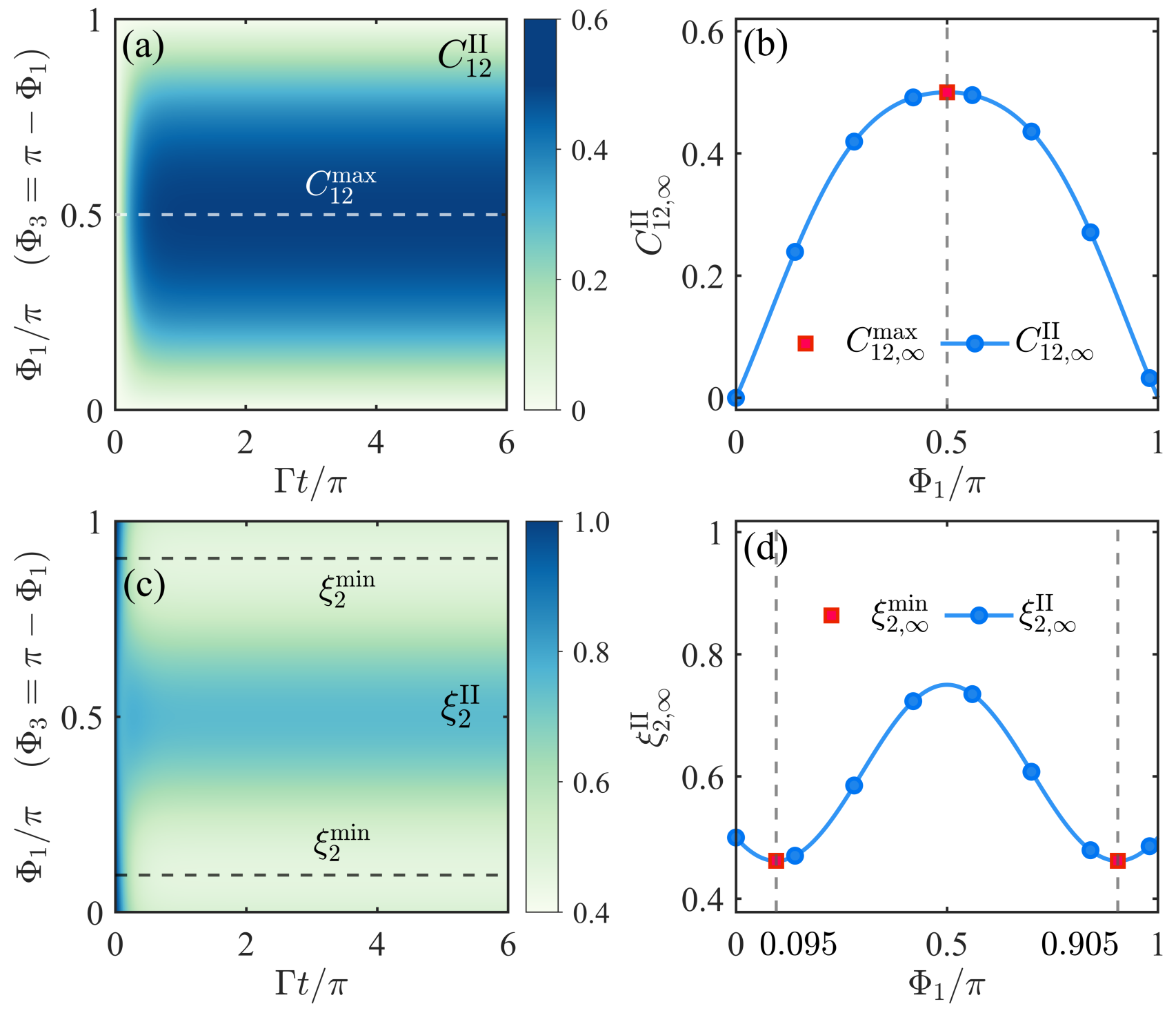}
    \caption{(a) Concurrence $C_{12}^{\mathrm{II}}$ as a function of the intra-atomic phase shift $\Phi_1$ and evolution time $\Gamma t$. (b) Corresponding persistent concurrence $C_{12,\infty}^{\mathrm{II}}$ as a function of $\Phi_1$. (c) Spin-squeezing parameter $\xi_2^{\mathrm{II}}$ as a function  of $\Phi_1$ and $\Gamma t$. (d) Corresponding persistent spin-squeezing parameter $\xi_{2,\infty}^{\mathrm{II}}$ as a function of $\Phi_1$. The dashed lines in (a) and (b) mark  $\Phi_1=\pi/2$, where the persistent concurrence is maximal. Those in (c) and (d) mark the optimal phase shifts $\Phi_1\simeq0.095\pi$ and $\pi-\Phi_1\simeq0.905\pi$, where the persistent spin-squeezing parameter is minimal. The red squares mark the concurrence maximum in (b) and the two squeezing minima in (d). Other parameters are $\Phi_2=\pi/2$, $\Phi_3=\pi-\Phi_1$, and $(\theta,\phi)=(\pi/2,0)$.}
    \label{FIG3}
\end{figure}
%%%改到这里
Figures~\figpanel{FIG3}{a} and \figpanel{FIG3}{c} show the dissipative evolution of the concurrence and spin-squeezing parameter, respectively. Starting from $C_{12}^{\mathrm{II}}(0)=0$ and $\xi_2^{\mathrm{II}}(0)=1$, both quantities approach the persistent values given in Eq.~\eqref{EQ21} after a transient of order $\Gamma t\sim1$. Because the nonzero collective decay rate is fixed at $4\Gamma$, the relaxation timescale depends only weakly on $\Phi_1$; the phase instead determines the branching between dark and bright components and thus the asymptotic values. In contrast to Case~I, the dark-state composition changes with $\Phi_1$: the weights of $|e_1g_2\rangle$ and $|g_1e_2\rangle$ in $|D_1^{II}\rangle$ are $\sin(\Phi_1/2)$ and $\cos(\Phi_1/2)$, respectively. Consequently, both $C_{12,\infty}^{II}$ and $\xi_{2,\infty}^{II}$ are tunable. Their optima occur at different phases: $C_{12,\infty}^{II}$ increases monotonically with $\eta$ and reaches $1/2$ at $\eta=1$ ($\Phi_1=\pi/2$), whereas $\xi_{2,\infty}^{II}$ reaches a minimum below $3/4$ at an intermediate $\eta$, indicating stronger persistent spin squeezing than in Case~I. At $\eta=1$, the dark state reduces to the Bell-type state $(|e_1g_2\rangle+|g_1e_2\rangle)/\sqrt{2}$, and the persistent values coincide with those of Case~I, $C_{12,\infty}^{II}=1/2$ and $\xi_{2,\infty}^{II}=3/4$. Thus Case~II connects continuously to Case~I at this point while providing stronger squeezing at intermediate phases. The phase-controlled mismatch between the optimal phases for concurrence and squeezing is a distinctive feature of Case~II.

\begin{figure}[htbp]
  \centering
  \includegraphics[width=1\linewidth]{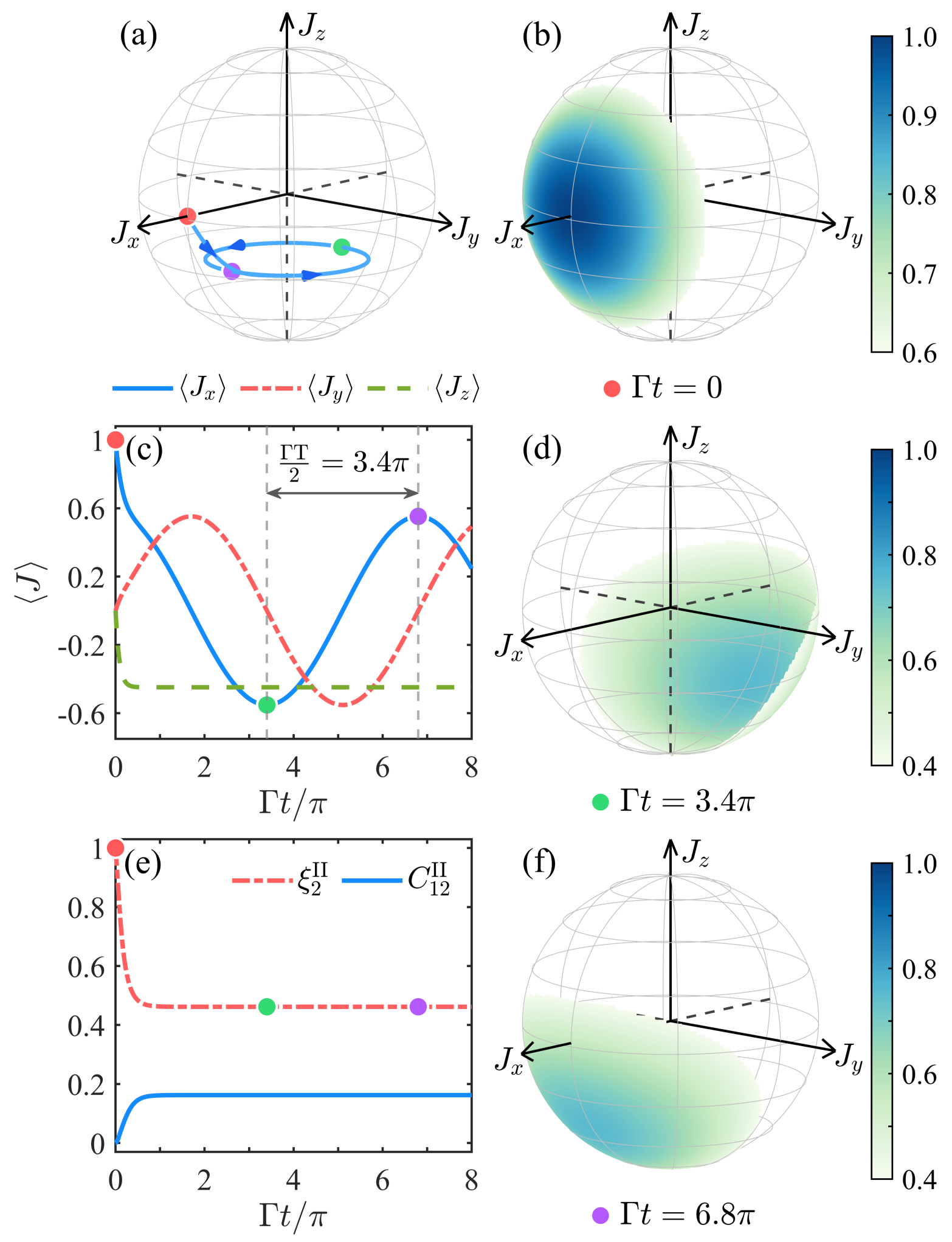}
  \caption{(a) Evolution trajectory of the mean collective spin on the Bloch sphere. (c) Mean collective-spin components $\langle J_x\rangle$, $\langle J_y\rangle$, and $\langle J_z\rangle$ as functions of $\Gamma t$. (e) Spin-squeezing parameter $\xi_2^{\mathrm{II}}$ and concurrence $C_{12}^{\mathrm{II}}$ as functions of $\Gamma t$. (b), (d), and (f) Husimi $Q$ distributions at $\Gamma t=0$, $3.4\pi$, and $6.8\pi$, respectively. The red, green, and purple markers in (a), (c), and (e) identify these three times, respectively. The vertical gray dashed lines and the double-headed arrow in (c) indicate the two long-time snapshots and the half-period $\Gamma T/2=3.4\pi$, respectively. The parameters are $\Phi_1\simeq0.095\pi$, $\Phi_2=\pi/2$, $\Phi_3=\pi-\Phi_1$, and $(\theta,\phi)=(\pi/2,0)$.}
    \label{FIG4}
\end{figure}

At the squeezing-optimal phase shift $\Phi_1\simeq0.095\pi$ and for the initial state $(\theta,\phi)=(\pi/2,0)$, Fig.~\figpanel{FIG4}{a} shows the trajectory of the mean collective spin on the Bloch sphere. After the initial dissipative transient, the mean spin precesses persistently about the $J_z$ axis at a fixed polar angle. As shown in Fig.~\figpanel{FIG4}{c}, $\langle J_z\rangle$ approaches a constant, whereas $\langle J_x\rangle$ and $\langle J_y\rangle$ undergo periodic oscillations with a relative phase of $\pi/2$, producing a circular trajectory in the $J_x$--$J_y$ plane. The common frequency shift in Eq.~\eqref{EQ19} produces the precession period $\Gamma T=2\pi/\sin\Phi_1\simeq6.8\pi$, so the green and purple points at $\Gamma t=3.4\pi$ and $6.8\pi$ are separated by half a period. Figure~\figpanel{FIG4}{e} further shows that the spin-squeezing parameter and concurrence approach $\xi_{2,\infty}^{\mathrm{II},\min}\simeq0.462$ and $C_{12,\infty}^{\mathrm{II}}(\Phi_1)\simeq0.163$, respectively. Thus, the mean spin continues to precess in the laboratory frame, while the persistent squeezing and concurrence remain constant. In the corotating frame, this precession is removed and the system is described by the stationary dark-state density matrix in Eq.~\eqref{EQ20}.

To visualize the quantum-state distribution on the Bloch sphere, the Husimi $Q$ function~\cite{PhysRevA.6.2211} is defined by 
\begin{equation} 
Q(\vartheta,\varphi;t)=\langle\psi_{\mathrm{CSS}}(\vartheta,\varphi)|\rho(t)|\psi_{\mathrm{CSS}}(\vartheta,\varphi)\rangle.
\label{EQ23} 
\end{equation}
Here, $(\vartheta,\varphi)$ specifies the orientation of the probe CSS and is distinct from the initial-state parameters $(\theta,\phi)$. The function $Q(\vartheta,\varphi;t)$ measures the overlap of $\rho(t)$ with CSSs oriented along different directions and provides a phase-space representation of the collective-spin fluctuations.

Figures~\figpanel{FIG4}{b}, \figpanel{FIG4}{d}, and \figpanel{FIG4}{f} show the Husimi $Q$ distributions at $\Gamma t=0$, $3.4\pi$, and $6.8\pi$, corresponding to the red, green, and purple points in Figs.~\figpanel{FIG4}{a}, \figpanel{FIG4}{c}, and \figpanel{FIG4}{e}. The initial distribution has the nearly isotropic transverse width characteristic of a CSS. After the dissipative transient, the distribution narrows along one transverse direction and broadens along the orthogonal direction, revealing the anisotropic spin fluctuations associated with spin squeezing. The distributions in Figs.~\figpanel{FIG4}{d} and \figpanel{FIG4}{f} exhibit the same degree of anisotropy but different orientations because they are separated by half a precession period. This confirms that the spin-squeezing parameter reaches a persistent value, while the mean spin and squeezing axis continue to precess about $J_z$. Owing to the two-atom system size, the Husimi distributions are more diffuse than those of many-atom collective-spin states.

\section{Persistent spin squeezing and multipartite entanglement in an array of $N$ giant atoms}
\label{section4}

\subsection{Symmetry-based reduction of the Hilbert-space dimension}
\label{section4a}

For an array of $N$ giant atoms, directly solving the master equation in the atomic product basis requires a Hilbert space of dimension $2^N$, and the computational complexity therefore grows exponentially with $N$. We first exploit the symmetries of the system to reduce the computational dimension. Throughout this section, the initial CSS is fixed at $(\theta,\phi)=(\pi/2,0)$, such that the initial mean spin points along the positive $J_x$ direction. Consequently, the alternating intra-atomic phase shift $\Phi$ is the sole optimization variable below.

We adopt the Case-II phase configuration by fixing the phase shift across every nearest-neighbor interatomic interval to
$\Phi_0=k_0(x_{j+1,1}-x_{j,2})=\pi/2$
and alternating the intra-atomic phase shifts between $\Phi$ and $\pi-\Phi$. Under this configuration, all giant atoms acquire the same waveguide-induced frequency shift $\Delta_j=\Gamma\sin\Phi$, while the effective coherent coupling between any two atoms vanishes. After transforming to the frame corotating with this common frequency shift, the master equation takes the form
\begin{equation}
\begin{aligned}
\dot{\rho}(t)
=4\Gamma\Bigg[
&-\frac{1}{2}S_{N,-}^{\dagger}S_{N,-}
\rho(t)
-\frac{1}{2}\rho(t)
S_{N,-}^{\dagger}S_{N,-}
\\
&+S_{N,-}\rho(t)S_{N,-}^{\dagger}
\Bigg].
\end{aligned}
\label{EQ24}
\end{equation}

We divide the odd- and even-numbered giant atoms into two sublattices, $A=\{1,3,5,\ldots\}$ and $B=\{2,4,6,\ldots\}$, containing $N_A=\lceil N/2\rceil$ and $N_B=\lfloor N/2\rfloor$ atoms, respectively. Defining the collective lowering operators $J_{A,-}=\sum_{j\in A}\sigma_j^-$ and $J_{B,-}=\sum_{j\in B}\sigma_j^-$, the jump operator is $S_{N,-}=\cos(\Phi/2)J_{A,-}-\sin(\Phi/2)J_{B,-}$. The initial CSS is invariant under arbitrary permutations within each sublattice, and the master equation contains only collective operators of the two sublattices. The dynamics is therefore confined to the tensor product of the fully symmetric Dicke subspaces of $A$ and $B$. This symmetry reduction is exact and introduces no additional dynamical approximation.

Let $|n_A\rangle_A$ and $|n_B\rangle_B$ denote the normalized symmetric Dicke states with $n_A$ and $n_B$ excitations in sublattices $A$ and $B$, respectively. The double-Dicke basis is defined by $|n_A,n_B\rangle=|n_A\rangle_A\otimes|n_B\rangle_B$, where $n_A=0,\ldots,N_A$ and $n_B=0,\ldots,N_B$. The Hilbert-space dimension is thus reduced exactly from $2^N$ in the atomic product basis to $(N_A+1)(N_B+1)$~\cite{dicke1954coherence,PhysRevA.98.063815}. In this basis, the initial CSS can be expanded as
\begin{equation}
\begin{aligned}
|\psi(0)\rangle
={}&
2^{-N/2}
\sum_{n_A=0}^{N_A}
\sum_{n_B=0}^{N_B}
\sqrt{
\binom{N_A}{n_A}
\binom{N_B}{n_B}
}
|n_A,n_B\rangle.
\end{aligned}
\label{EQ25}
\end{equation}

In the long-time limit, the radiative components are transferred stepwise into the dark subspace through collective dissipation. For $0<\Phi<\pi$ and each $M=0,1,\ldots,N_B$, the double-Dicke subspace with total excitation number $M$ contains a unique normalized dark state of the form
\begin{equation}
\begin{aligned}
|D_M(\Phi)\rangle
={}&
\mathcal N_M(\Phi)
\sum_{n_A=0}^{M}
w_{M,n_A}(\Phi)
|n_A,M-n_A\rangle,
\\
\mathcal N_M(\Phi)
={}&
\left[
\sum_{n_A=0}^{M}
\left|w_{M,n_A}(\Phi)\right|^2
\right]^{-1/2}.
\end{aligned}
\label{EQ26}
\end{equation}
where
\begin{equation}
w_{M,n_A}(\Phi)=
\left(\tan\frac{\Phi}{2}\right)^{n_A}
\frac{\binom{M}{n_A}}
{\sqrt{\binom{N_A}{n_A}\binom{N_B}{M-n_A}}}.
\label{EQ27}
\end{equation}
These states are annihilated by the collective jump operator, $S_{N,-}|D_M(\Phi)\rangle=0$, and are therefore dark, form an orthonormal set, $\langle D_M(\Phi)|D_{M'}(\Phi)\rangle=\delta_{MM'}$, and reduce for $M=0$ to the collective ground state, $|D_0(\Phi)\rangle=|g\rangle^{\otimes N}$. The dark subspace within the double-Dicke symmetric space is therefore spanned by $\{|D_M(\Phi)\rangle\}_{M=0}^{N_B}$ and has dimension $N_B+1$.

Unlike at the symmetric point $\Phi=\pi/2$, $S_{N,-}^{\dagger}$ does not generate independent dissipative ladders when $\Phi\neq\pi/2$. The transfer of radiative components into the dark subspace must therefore be evaluated by resolving the dynamics into sectors of fixed total excitation number. The projector onto the sector with $q$ excitations is
\begin{equation}
\Pi_q=\sum_{n_A=n_q^-}^{n_q^+}|n_A,q-n_A\rangle\langle n_A,q-n_A|.
\label{EQ28}
\end{equation}
Here, $n_q^-=\max(0,q-N_B)$ and $n_q^+=\min(N_A,q)$ denote the lower and upper bounds allowed by the sublattice excitation numbers, respectively. The master equation for the excitation blocks can then be written as
\begin{equation}
\begin{aligned}
\dot{\rho}_{qq'}(t)
={}&
4\Gamma S_{q+1}\rho_{q+1,q'+1}(t)S_{q'+1}^{\dagger}
\\
&-2\Gamma
\left[
K_q\rho_{qq'}(t)
+\rho_{qq'}(t)K_{q'}
\right].
\end{aligned}
\label{EQ29}
\end{equation}
Here, $S_q=\Pi_{q-1}S_{N,-}\Pi_q$, $K_q=S_q^\dagger S_q$, and $\rho_{qq'}(t)=\Pi_q\rho(t)\Pi_{q'}$. The first term describes the transfer of populations and coherences from the next-higher excitation blocks through quantum jumps, whereas the second describes the decay of the radiative components within the current block.

From Eq.~\eqref{EQ25}, the component of the initial CSS in the sector with $q$ excitations is
\begin{equation}
\begin{aligned}
|\psi_q\rangle
={}&2^{-N/2}\sum_{n_A=n_q^-}^{n_q^+}\sqrt{\binom{N_A}{n_A}\binom{N_B}{q-n_A}}|n_A,q-n_A\rangle.
\end{aligned}
\label{EQ30}
\end{equation}
To describe the transfer of a density-matrix block through one dissipative transition, we define
\begin{equation}
\mathcal T_{q,q'}[X]=4\Gamma\int_0^\infty S_qe^{-2\Gamma K_qt}
X e^{-2\Gamma K_{q'}t}S_{q'}^\dagger\,dt.
\label{EQ31}
\end{equation}
This map transfers an operator $X$ from the $(q,q')$ excitation block to the $(q-1,q'-1)$ block. It can be evaluated directly from the spectral decompositions of the finite-dimensional matrices $K_q$ and $K_{q'}$, without explicit long-time integration of the full master equation. The composite map describing $\nu$ successive transitions is
\begin{equation}
\mathcal T_{M,M'}^{(\nu)}
=
\begin{cases}
\mathcal I, & \nu=0,\\[1mm]
\mathcal T_{M+1,M'+1}\circ\cdots\circ
\mathcal T_{M+\nu,M'+\nu}, & \nu\geqslant1.
\end{cases}
\label{EQ32}
\end{equation}
Here, $\mathcal I[X]=X$ is the identity superoperator corresponding to $\nu=0$. For $\nu\geqslant1$, the composite map describes $\nu$ successive dissipative transitions from the $(M+\nu,M'+\nu)$ block to the $(M,M')$ block, with the rightmost map acting first. 

The stationary dark-state density matrix in the corotating frame is then
\begin{widetext}
\begin{equation}
\begin{aligned}
\rho_{\mathrm{dark}}^\infty(\Phi)
={}&
\sum_{M,M'=0}^{N_B}
R_{MM'}(\Phi)
|D_M(\Phi)\rangle
\langle D_{M'}(\Phi)|,
\\
R_{MM'}(\Phi)
={}&
\sum_{\nu=0}^{\min(N-M,N-M')}
\Bigl\langle D_M(\Phi)\Bigl|
\mathcal T_{M,M'}^{(\nu)}
\left[
|\psi_{M+\nu}\rangle
\langle\psi_{M'+\nu}|
\right]
\Bigr|D_{M'}(\Phi)\Bigr\rangle.
\end{aligned}
\label{EQ33}
\end{equation}
\end{widetext}
The term with $\nu=0$ represents the direct projection of the initial state onto the dark subspace, whereas the terms with $\nu\geqslant1$ describe the transfer of the initial radiative populations and coherences into the dark subspace through $\nu$ dissipative transitions. Equation~\eqref{EQ33} therefore includes both the initial dark-state components and all contributions delivered to the dark subspace by collective dissipation. The matrix elements satisfy $R_{M'M}(\Phi)=R_{MM'}^{*}(\Phi)$ and $\sum_{M=0}^{N_B}R_{MM}(\Phi)=1$, ensuring the Hermiticity and normalization of $\rho_{\mathrm{dark}}^\infty(\Phi)$.

In summary, sublattice permutation symmetry reduces the Hilbert-space dimension exactly from $2^N$ to $(N_A+1)(N_B+1)$. Resolving the dynamics into excitation sectors further limits the maximum dimension of the matrices $K_q$ to $N_B+1$, while the stationary dark-state density matrix is supported on the $(N_B+1)$-dimensional dark subspace. For the fixed initial CSS, this approach avoids long-time evolution in the full $2^N$-dimensional Hilbert space and enables an efficient one-parameter scan of $\Phi$ for persistent spin squeezing and multipartite entanglement in large giant-atom arrays.

\subsection{Maximum persistent QFI and the QFI-certified lower bound on the entanglement depth}
\label{section4b}

To characterize the collective multipartite entanglement of the stationary dark state, we diagonalize the dark-state density matrix $\rho_{\mathrm{dark}}^\infty(\Phi)$ given in Eq.~\eqref{EQ33}. Its spectral decomposition reads
\begin{equation}
\rho_{\mathrm{dark}}^\infty(\Phi)=\sum_{a=1}^{N_B+1}\lambda_a|\lambda_a\rangle\langle\lambda_a|.
\label{EQ34}
\end{equation}
Here, $\lambda_a$ and $|\lambda_a\rangle$ are the eigenvalues and eigenstates of the dark-state density matrix, respectively, with $\lambda_a\geqslant0$ and $\sum_{a=1}^{N_B+1}\lambda_a=1$. Their dependence on $\Phi$ is left implicit. For the collective-spin generator $J_{\boldsymbol n}=n_xJ_x+n_yJ_y+n_zJ_z$ along a unit vector $\boldsymbol n=(n_x,n_y,n_z)^{\mathrm T}$, where $J_\alpha=\frac{1}{2}\sum_{j=1}^{N}\sigma_j^\alpha$, the QFI is~\cite{helstrom1976quantum,holevo1982probabilistic,PhysRevLett.72.3439}
\begin{equation}
F\!\left[\rho_{\mathrm{dark}}^\infty(\Phi),J_{\boldsymbol n}\right]=2\sum_{\substack{a,b\\\lambda_a+\lambda_b>0}}\frac{(\lambda_a-\lambda_b)^2}{\lambda_a+\lambda_b}\left|\langle\lambda_a|J_{\boldsymbol n}|\lambda_b\rangle\right|^2.
\label{EQ35}
\end{equation}
The sum in this expression is formally taken over the full Hilbert space and therefore includes zero-eigenvalue states outside the dark subspace.

To retain contributions from zero-eigenvalue states outside the dark subspace without constructing the full $2^N$-dimensional Hilbert space, Eq.~\eqref{EQ35} can be rewritten as~\cite{toth2014quantum}
\begin{equation}
\begin{aligned}
F\!\left[\rho_{\mathrm{dark}}^\infty(\Phi),J_{\boldsymbol n}\right]
={}&4\operatorname{Tr}\!\left[\rho_{\mathrm{dark}}^\infty(\Phi)\mathcal K_{\boldsymbol n}\right]\\
&-8\sum_{\substack{a,b=1\\\lambda_a+\lambda_b>0}}^{N_B+1}
\frac{\lambda_a\lambda_b}{\lambda_a+\lambda_b}
\left|\langle\lambda_a|\mathcal J_{\boldsymbol n}|\lambda_b\rangle\right|^2.
\end{aligned}
\label{EQ36}
\end{equation}
Here, $\mathcal J_{\boldsymbol n}$ and $\mathcal K_{\boldsymbol n}$ are the first- and second-moment matrices in the orthonormal dark-state basis $\{|D_M(\Phi)\rangle\}$, with elements
\begin{equation}
\begin{aligned}
[\mathcal J_{\boldsymbol n}]_{MM'}
&=\langle D_M(\Phi)|J_{\boldsymbol n}|D_{M'}(\Phi)\rangle,\\
[\mathcal K_{\boldsymbol n}]_{MM'}
&=\langle D_M(\Phi)|J_{\boldsymbol n}^{2}|D_{M'}(\Phi)\rangle.
\end{aligned}
\label{EQ37}
\end{equation}
The matrix $\mathcal K_{\boldsymbol n}$ is evaluated directly from the original operator $J_{\boldsymbol n}^{2}$ and cannot generally be replaced by $\mathcal J_{\boldsymbol n}^{\,2}$. Whereas $\mathcal J_{\boldsymbol n}^{\,2}$ includes only intermediate states within the dark subspace, $\mathcal K_{\boldsymbol n}$ also retains contributions from intermediate states outside the dark subspace, ensuring agreement with the full-space QFI.

\begin{figure*}[htbp]
    \centering
    \includegraphics[width=1\linewidth]{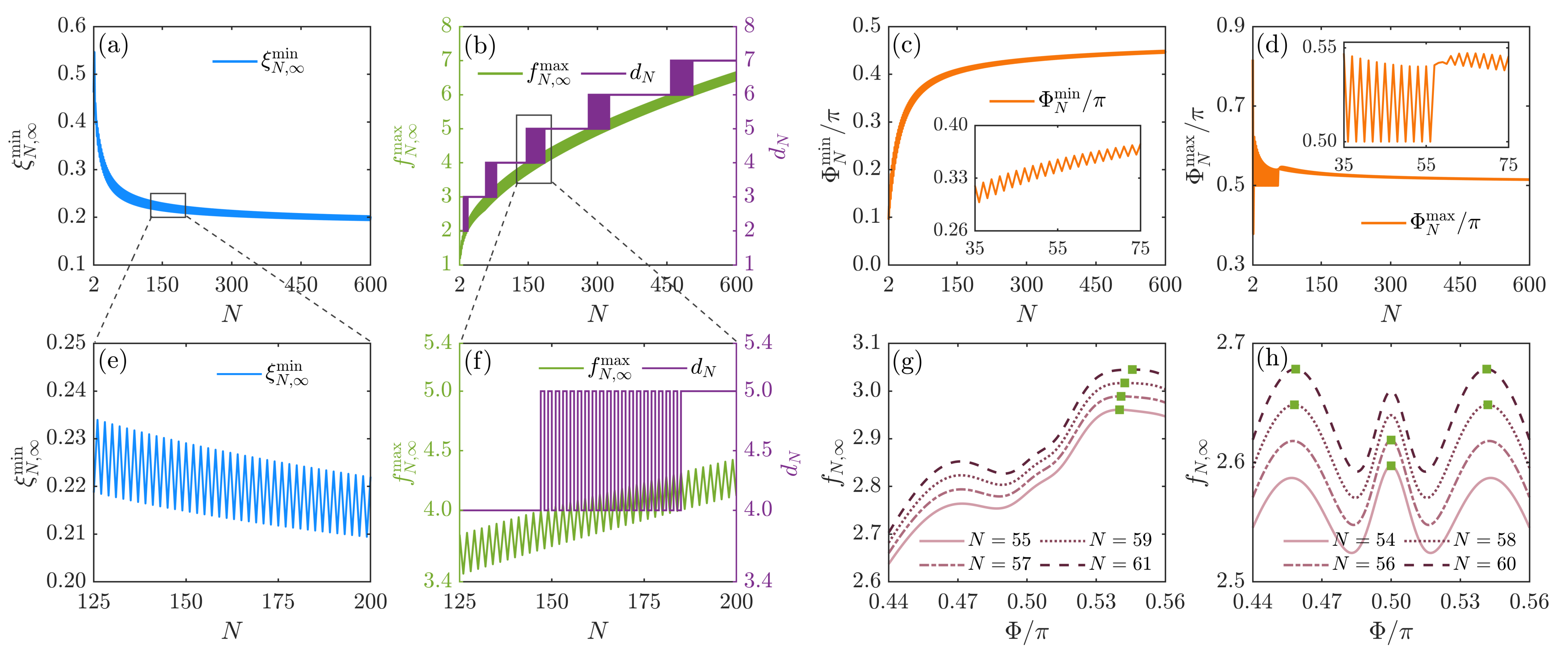}
\caption{(a) Minimum persistent spin-squeezing parameter $\xi_{N,\infty}^{\mathrm{min}}$ as a function of the atom number $N$. (b) Maximum persistent QFI density $f_{N,\infty}^{\mathrm{max}}$ (green, left axis) and the corresponding QFI-certified lower bound on the entanglement depth $d_N$ (purple, right axis) as functions of $N$. (c) Representative optimal phase shift $\Phi_N^{\mathrm{min}}/\pi$ corresponding to the minimum persistent spin-squeezing parameter in (a) as a function of $N$. (d) Representative optimal phase shift $\Phi_N^{\mathrm{max}}/\pi$ corresponding to the maximum persistent QFI density in (b) as a function of $N$. (e) Enlarged view of the boxed region in (a) over $125\leqslant N\leqslant 200$. (f) Enlarged view of the boxed region in (b) over the same range. (g) Persistent QFI density $f_{N,\infty}$ as a function of $\Phi/\pi$ for the odd atom numbers $N=55,57,59,$ and $61$. (h) The corresponding phase dependence for the even atom numbers $N=54,56,58,$ and $60$. The green squares in (g) and (h) mark the global maxima, and the vertical dashed lines indicate $\Phi=\pi/2$. Other parameters are $\Phi_0=\pi/2$ and $(\theta,\phi)=(\pi/2,0)$.}
    \label{FIG5}
\end{figure*}

For a given alternating intra-atomic phase shift $\Phi$, the persistent QFI optimized over the collective-spin direction is defined as
\begin{equation}
F_{N,\infty}(\Phi)
=
\max_{\lVert\boldsymbol n\rVert=1}
F\!\left[
\rho_{\mathrm{dark}}^\infty(\Phi),
J_{\boldsymbol n}
\right].
\label{EQ38}
\end{equation}
The corresponding persistent QFI density is $f_{N,\infty}(\Phi)=F_{N,\infty}(\Phi)/N$. Further optimization over $0<\Phi<\pi$ defines the maximum persistent QFI as $F^{\mathrm{max}}_{N,\infty}=\max_{0<\Phi<\pi}F_{N,\infty}(\Phi)$ and the corresponding maximum persistent QFI density as $f^{\mathrm{max}}_{N,\infty}=F^{\mathrm{max}}_{N,\infty}/N$. For fully separable states, $f^{\mathrm{max}}_{N,\infty}\leqslant1$. Therefore, $f^{\mathrm{max}}_{N,\infty}>1$ provides a rigorous witness of multipartite entanglement in the stationary dark state.

To further characterize the multipartite-entanglement structure, we use the maximum persistent QFI to obtain the QFI-certified lower bound on the entanglement depth. A pure $N$-particle state is $\ell$-producible if it can be written as a product of states involving at most $\ell$ particles, while a mixed state is $\ell$-producible if it is a convex mixture of such pure states~\cite{PhysRevLett.86.4431}.

For an $N$-particle system, let $s_\ell=\lfloor N/\ell\rfloor$ and $r_\ell=N-s_\ell\ell$, with $0\leqslant r_\ell<\ell$. Any $\ell$-producible state satisfies the QFI bound $F\leqslant s_\ell\ell^2+r_\ell^2$~\cite{PhysRevA.85.022321,PhysRevA.85.022322}. Therefore, if
\begin{equation}
F^{\mathrm{max}}_{N,\infty}>s_\ell\ell^2+r_\ell^2,
\label{EQ39}
\end{equation}
the corresponding QFI-optimized stationary dark state is not $\ell$-producible and must have an entanglement depth of at least $\ell+1$. Accordingly, the QFI-certified lower bound on the entanglement depth is defined as~\cite{PhysRevA.85.022321,PhysRevA.85.022322}
\begin{equation}
d_N=1+\max\left\{\ell\,\middle|\,F^{\mathrm{max}}_{N,\infty}>s_\ell\ell^2+r_\ell^2\right\}.
\label{EQ40}
\end{equation}
Here, the maximum is taken over the integers $\ell=1,\ldots,N-1$. If the set is empty, we take $d_N=1$. Thus, $d_N=d$ certifies that the stationary dark state contains entanglement involving at least $d$ particles and therefore provides a rigorous lower bound on the actual entanglement depth.

\subsection{Atom-number dependence of persistent spin squeezing and multipartite entanglement}
\label{section4c}

With the initial CSS fixed at $(\theta,\phi)=(\pi/2,0)$, the alternating intra-atomic phase shift $\Phi$ is the only tunable system parameter optimized below. For even $N$, the persistent quantities are invariant under $\Phi\rightarrow\pi-\Phi$, and when two symmetry-related optima coexist, we report the representative satisfying $\Phi\geqslant\pi/2$. For odd $N$, the sublattice imbalance $N_A=N_B+1$ lifts this symmetry, and we report the global optimum over $0<\Phi<\pi$. We denote the minimum persistent spin-squeezing parameter obtained by optimizing over $\Phi$ by $\xi_{N,\infty}^{\mathrm{min}}$ and the corresponding phase shift by $\Phi_N^{\mathrm{min}}$. Figure~\figpanel{FIG5}{a} shows that $\xi_{N,\infty}^{\mathrm{min}}$ decreases overall with increasing atom number $N$, demonstrating an enhancement of the optimal persistent spin squeezing. Correspondingly, $\Phi_N^{\mathrm{min}}$ approaches $\pi/2$ overall while retaining a finite-size even--odd oscillation, as shown in Fig.~\figpanel{FIG5}{c}. The two parity branches of $\xi_{N,\infty}^{\mathrm{min}}$ are further resolved in Fig.~\figpanel{FIG5}{e}. For even $N$, the two sublattices contain equal numbers of atoms, $N_A=N_B$, leading to more symmetric excitation weights between them. For odd $N$, $N_A=N_B+1$, and the additional atom introduces a sublattice imbalance that modifies the excitation weights and collective-spin fluctuations in the stationary dark state. This difference produces the parity dependence of both $\Phi_N^{\mathrm{min}}$ and $\xi_{N,\infty}^{\mathrm{min}}$. As $N$ increases, the relative effect of the one-atom imbalance diminishes, causing the even--odd oscillations to weaken while the persistent spin squeezing continues to improve overall.

The same dark-state structure governs the persistent multipartite entanglement. We denote the maximum persistent QFI density obtained by optimizing over $\Phi$ by $f_{N,\infty}^{\mathrm{max}}$ and the corresponding representative phase shift by $\Phi_N^{\mathrm{max}}$. As shown in Fig.~\figpanel{FIG5}{b}, $f_{N,\infty}^{\mathrm{max}}$ increases overall with $N$ and remains above the separability threshold of unity throughout the range considered. As the system size increases, the dark subspace contains more excitation sectors, allowing the stationary dark state to retain populations and coherences among a larger number of dark-state components and thereby enhancing its response to collective-spin rotations. Meanwhile, $\Phi_N^{\mathrm{max}}$ approaches $\pi/2$ overall but exhibits a small jump for $40\lesssim N\lesssim60$, as shown in Fig.~\figpanel{FIG5}{d}. The phase-resolved curves in Fig.~\figpanel{FIG5}{h} reveal the origin of this feature. For even $N$ in this range, the central peak of $f_{N,\infty}(\Phi)$ at $\Phi=\pi/2$ decreases relative to the two off-center peaks, which become the global maxima once they exceed the central peak. The maximizing phase therefore switches from $\pi/2$ to one of the neighboring off-center branches. By contrast, the off-center maximum for odd $N$ evolves continuously with $N$, as illustrated in Fig.~\figpanel{FIG5}{g}. The jump in $\Phi_N^{\mathrm{max}}$ thus represents a switch between competing maxima of the QFI landscape rather than a discontinuity in $f_{N,\infty}^{\mathrm{max}}$, which retains its overall growth for both parities.

The QFI-certified lower bound on the entanglement depth, $d_N$, is integer valued because it is determined by a discrete hierarchy of $\ell$-producibility bounds. Consequently, $d_N$ increases stepwise as $F_{N,\infty}^{\mathrm{max}}$ crosses successive thresholds, as shown in Fig.~\figpanel{FIG5}{b}. For $\ell\ll N$, these thresholds satisfy $s_\ell\ell^2+r_\ell^2\simeq N\ell$, yielding $d_N\simeq\lceil f_{N,\infty}^{\mathrm{max}}\rceil$. Hence, when the even--odd oscillations of the QFI density straddle an integer threshold, they produce the short-range alternation of $d_N$ resolved in Fig.~\figpanel{FIG5}{f}.

In summary, increasing the atom number enhances the optimal persistent spin squeezing, raises the maximum persistent QFI density, and improves the QFI-certified lower bound on the entanglement depth. The finite-size even--odd oscillations and the local branch switching of the QFI-optimal phase arise from the phase-dependent dark-state structure without altering the overall trends with $N$. Because $\xi_{N,\infty}^{\mathrm{min}}$ and $f_{N,\infty}^{\mathrm{max}}$ probe different combinations of dark-state populations, coherences, and collective-spin fluctuations, $\Phi_N^{\mathrm{min}}$ and $\Phi_N^{\mathrm{max}}$ generally differ. Optimal persistent spin squeezing and maximum persistent QFI density therefore cannot, in general, be attained at the same phase shift.

\section{Conclusions}
\label{section5}

We have shown that multipath interference in giant-atom arrays coupled to a common vacuum waveguide can autonomously generate and sustain spin squeezing and entanglement from an initial CSS without continuous driving or nonclassical input fields. The persistence of these quantum correlations originates from a collective dark subspace into which radiative populations and coherences are transferred through dissipation. For two giant atoms, requiring the zero-decay collective mode to remain invariant under the effective Hamiltonian yields two distinct dark-state branches. In Case I, the single-excitation dark state is a maximally entangled Bell state, and varying the phase shifts along the dark-state branch changes the relaxation rate and the common precession frequency while leaving the persistent concurrence and spin squeezing unchanged, except at the fully decoupled point. In Case II, the phase shift controls both the dark-state composition and the dissipative branching into the dark subspace. The maximum persistent concurrence is $C_{12,\infty}^{\mathrm{II},\max}=1/2$ at $\Phi_1=\pi/2$, whereas the strongest persistent spin squeezing is $\xi_{2,\infty}^{\mathrm{II},\min}\simeq0.462$ at $\Phi_1\simeq0.095\pi$ and $0.905\pi$. These optima occur at different phase shifts because concurrence and spin squeezing probe different combinations of dark-state populations, coherences, and collective-spin fluctuations.

For an array of $N$ giant atoms, sublattice permutation symmetry reduces the Hilbert-space dimension exactly from $2^N$ to $(N_A+1)(N_B+1)$, while excitation-sector transfer maps allow the stationary dark-state density matrix in the corotating frame to be constructed directly in a dark subspace of dimension $N_B+1$. This approach avoids long-time propagation of the full master equation and enables calculations for systems containing up to $N=600$ atoms. Optimization over the alternating intra-atomic phase shift shows that the minimum persistent spin-squeezing parameter decreases overall with $N$, whereas the maximum persistent QFI density and its certified lower bound on the entanglement depth increase. The finite-size even--odd oscillations arise from the different sublattice structures for even and odd $N$ and weaken as the relative sublattice imbalance decreases. The phase shifts that optimize spin squeezing and QFI both approach $\pi/2$ overall but generally remain distinct. In addition, the local jump of the QFI-optimal phase for $40<N<60$ results from a switch between competing central and off-center maxima of the phase-dependent QFI, rather than from a discontinuity in the maximum QFI itself. The entanglement-depth bound consequently grows stepwise and exhibits short-range parity alternation when the QFI oscillations cross successive $\ell$-producibility thresholds.

These results establish phase-controlled collective dissipation in giant-atom waveguide QED as a scalable mechanism for the autonomous generation and persistent protection of many-body quantum resources. More broadly, they demonstrate how dark-state populations and coherences can be engineered through multipath interference to control spin squeezing and multipartite entanglement, providing a promising framework for quantum metrology and quantum information processing.

\section*{Acknowledgments}

This work is supported by the National Natural Science Foundation of China  (Grants No. 12564047, No. 11874004, No. 11204019, and No. 12564048).

\bibliography{GA_ref.bib}
\end{document}